\documentclass[11pt,letterpaper]{article}
\usepackage{iftex}
\ifPDFTeX
  \usepackage[T1]{fontenc}
  \usepackage{newtxtext}
\else
  \usepackage{fontspec}
\fi
\usepackage[letterpaper,margin=1in]{geometry}
\usepackage{amsmath,amssymb,graphicx,booktabs,placeins}
\usepackage[super,sort&compress,numbers]{natbib}

\usepackage{caption}
\usepackage[hidelinks,unicode]{hyperref}
\graphicspath{{Figures/}}
\newcommand{\papertitle}{Hidden Local Symmetry Breaking and the Evolution from Long-Range Order to Short-Range Magnetic Correlations in Mg\textsuperscript{2+}-Substituted Mn\textsubscript{3}TeO\textsubscript{6}}
\newcommand{\paperheading}[1]{
  \begin{center}
  {\Large\bfseries #1\par}
  \vspace{1.1em}
  K. Ramesh Kumar\textsuperscript{1}, Athira Babu\textsuperscript{1}, Leighanne C. Gallington\textsuperscript{2}, Mohamed Kandil\textsuperscript{3}, Pradip Karki\textsuperscript{3}, Xudong Huai\textsuperscript{1},
  Wencan Jin\textsuperscript{3}, and Thao T. Tran\textsuperscript{1,4*}\par
  \vspace{0.6em}
  {\small
  \textsuperscript{1}Department of Chemistry, Clemson University, Clemson, South Carolina 29634, United States\par
  \textsuperscript{2}X-ray Science Division, Advanced Photon Source, Argonne National Laboratory, Argonne, Illinois 60439, United States\par
  \textsuperscript{3}Department of Physics, Auburn University, Auburn, Alabama 36849, United States\par
  \textsuperscript{4}Department of Physics and Astronomy, Clemson University, Clemson, South Carolina 29634, United States\par
  \vspace{0.35em}
  \textsuperscript{*}Corresponding author. \href{mailto:thao@clemson.edu}{thao@clemson.edu}\par}
  \end{center}
}

\begin{document}

\paperheading{\papertitle}

\begin{abstract}
Understanding how local symmetry and electronic structure govern magnetic phase evolution is important for controlling magnetic correlations across length and energy scales, but it remains a fundamental challenge. We study the emergence of magnetic correlations in Mn\textsubscript{3\textminus{}\textit{x}}Mg\textsubscript{\textit{x}}TeO\textsubscript{6} (\(0.75 \leq x \leq 2.25\)). With increasing Mg\textsuperscript{2+} content, the N\'eel temperature and the magnitude of the Curie--Weiss temperature progressively decrease, accompanied by a broadening of the sharp anomaly in heat capacity. The recovery of magnetic entropy approaching \(R\ln 6\) per mole of Mn, the expected value for spin-5/2, indicates that the high-spin configuration is preserved despite substantial changes in collective magnetic behavior. At high substitution level \textit{x} = 2.25, the emergence of non-Curie power-law behavior suggests short-range magnetic correlations. Pair distribution function analysis and second-harmonic generation provide evidence consistent with local inversion symmetry breaking despite the preservation of average centrosymmetric trigonal structure. Bonding analysis and spin density maps provide microscopic insights into the perturbations of magnetic exchange pathways upon substitution. These results suggest that the interplay between magnetic lattice topology, local symmetry, and electronic structure plays a vital role in the evolution from long-range to short-range magnetic correlations, highlighting the potential of local chemical modification as a design parameter for controlling collective magnetic states.
\end{abstract}

The emergence of collective magnetic states in crystalline solids is governed by the interplay between magnetic lattice topology, local symmetry, and electronic structure.\cite{Moessner2006,Ong2004,Ramirez1994,Moessner2001,Lacroix2011,Ramirez1996} In geometrically frustrated magnets, the competing interaction between nearly degenerate spin states can destabilize long-range magnetic order while enabling short-range spin correlations to persist.\cite{Lee1996,Ramirez2025} Depending on the interplay between local structural and electronic environments and microscopic interactions, frustrated magnets can host a diverse set of unconventional magnetic states characterized by short-range correlations in the absence of conventional long-range order. Examples include spin liquids, spin ice, random-singlet states, spin-orbital liquids, cluster glass, and Griffith-like behavior--locally correlated magnetic regions embedded within a globally magnetically disordered system.\cite{Li2019,Balents2010,Chamorro2021,Sakakibara2003,Huang2016,Zimmer2014,Andreanov2010,Kimchi2018,Griffiths1969,Issaoui2013,Deisenhofer2005,Greedan1986,Gingras1997} Despite growing interest in realizing such unconventional states of matter, a fundamental challenge in frustrated magnets research is understanding how perturbations to the local chemical and electronic environments reshape exchange pathways and, consequently, the nature, energy and length scales of magnetic correlations. 

Chemical substitution is a powerful means of modifying frustrated magnetic lattices. Beyond modulating magnetic site occupancy and lattice connectivity, substitution can introduce local structural distortions, electronic heterogeneity, altered orbital overlap, exchange geometries, and changes in the distribution of magnetic exchange interactions. In frustrated systems, where competing magnetic configurations can be separated by relatively small energy differences, such perturbations may profoundly influence the collective behavior. Indeed, the sensitivity of states of matter to local structural and electronic environments is illustrated by several systems.\cite{LocalStructure,Geneva,Paul,egami2007local,frandsen2024new,lawrence2023fe} In the fluoride pyrochlore NaCdCu\textsubscript{2}F\textsubscript{7}, mixed occupancy of nonmagnetic cation sites by Na\textsuperscript{+} and Cd\textsuperscript{2+} introduces variations in the local structural and electronic environments of Cu\textsuperscript{2+} moments, resulting in a distribution of magnetic exchange strengths and lengths and thus random-singlet formation.\cite{Kancko2026} In chemically substituted manganites, spatially heterogeneous magnetic interactions can give rise to a rare disorder-induced magnetic phase, in which local regions develop strong magnetic correlations or local ordering while the system as a whole remains magnetically disordered, which persists above the bulk long-range magnetic order temperature.\cite{Griffiths1969,Issaoui2013,Deisenhofer2005}

\begin{figure}[!t]
  \centering
  \includegraphics[width=1\linewidth,height=0.27\textheight,keepaspectratio]{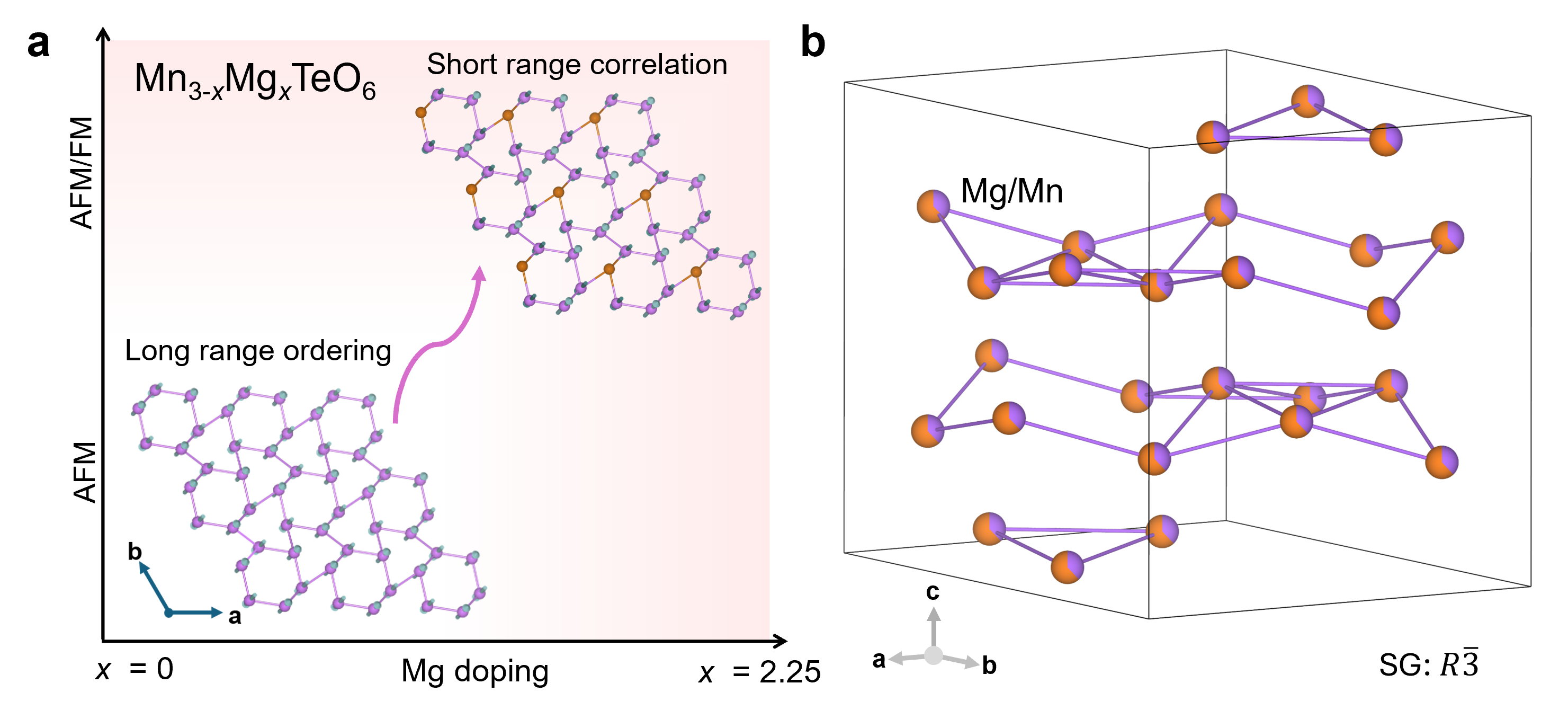}
  \captionsetup{skip=4pt}
  \caption{(a) Magnetic sublattice of Mn\textsubscript{3\textminus{}\textit{x}}Mg\textsubscript{\textit{x}}TeO\textsubscript{6} viewed along the \(c\) axis, illustrating the evolution from long-range order to short-range correlations with Mg substitution.
  (b) Trigonal crystal structure showing the shared Mn/Mg site.}
  \label{fig:1}
\end{figure}

Transition-metal tellurates provide a chemically versatile model system for studying the role of local symmetry and electronic structure in the evolution of magnetic states.\cite{Sondarva2021,FernandezCatala2023} Co substitution in polar Ni\textsubscript{3}TeO\textsubscript{6} enables the tunability of magnetic structures and magnetoelectric responses.\cite{Zhang2023} Mn\textsubscript{3}TeO\textsubscript{6} crystallizes in a centrosymmetric trigonal structure and develops incommensurate antiferromagnetic (AFM) order below 23~K.\cite{Elliston1974,Ivanov2011} The nonmagnetic analogue Mg\textsubscript{3}TeO\textsubscript{6} adopts the same centrosymmetric trigonal structure (space group \(R\bar{3}\)).\cite{Schulz1971,Ivanov2011}
Isovalent substitution of Mg\textsuperscript{2+} for Mn\textsuperscript{2+} therefore reduces the number of magnetic neighbors per Mn site while preserving the average trigonal structure (Figure~\ref{fig:1}a).
Here, we investigate the evolution of magnetic correlations in Mn\textsubscript{3\textminus{}\textit{x}}Mg\textsubscript{\textit{x}}TeO\textsubscript{6} (\(0.75 \leq x \leq 2.25\)) by integrating magnetic and thermodynamic measurements, average and local structural characterization, second-harmonic generation, and electronic structure calculations and chemical bonding analysis. 

In both Mn\textsubscript{3}TeO\textsubscript{6} and Mg\textsubscript{3}TeO\textsubscript{6}, the divalent cation occupies a single crystallographic site, the general \(18f\) position of space group \(R\bar{3}\) (No.~148), within a distorted octahedron (Figure~\ref{fig:1}b and Table~S1).\cite{Schulz1971,Ivanov2011}
In Mn\textsubscript{3}TeO\textsubscript{6}, this distortion gives rise to six symmetry-independent Mn--O distances spanning 2.09--2.37~\AA{}.
The two crystallographically distinct Te sites have similar octahedral coordination, with Te--O distances of 1.926 and 1.927~\AA{}, respectively (Table~S2).

Within the \(ab\) plane, the Mn sites form a distorted trigonal sublattice with Mn--Mn distances of 3.16 and 3.23~\AA{} (Figure~\ref{fig:1} and Table~S2).
Mn--O--Mn bridges with bond angles of \(94.02^\circ\) to \(118.07^\circ\) connect neighboring high-spin Mn\textsuperscript{2+} (\textit{d}\textsuperscript{5}) moments, while connectivity through TeO\textsubscript{6} octahedra provide longer Mn--O--Te--O--Mn exchange pathways.
Neutron diffraction established that Mn\textsubscript{3}TeO\textsubscript{6} develops incommensurate AFM order with propagation vector \(\mathbf{k}=(0,0,0.4302(1))\).\cite{Ivanov2011}
Replacing Mn\textsuperscript{2+} with nonmagnetic Mg\textsuperscript{2+} on the \(18f\) site interrupts both types of exchange pathways and reduces the connectivity of the Mn sublattice.

\begin{figure}[!t]
  \centering
  \includegraphics[width=1\linewidth,height=0.67\textheight,keepaspectratio]{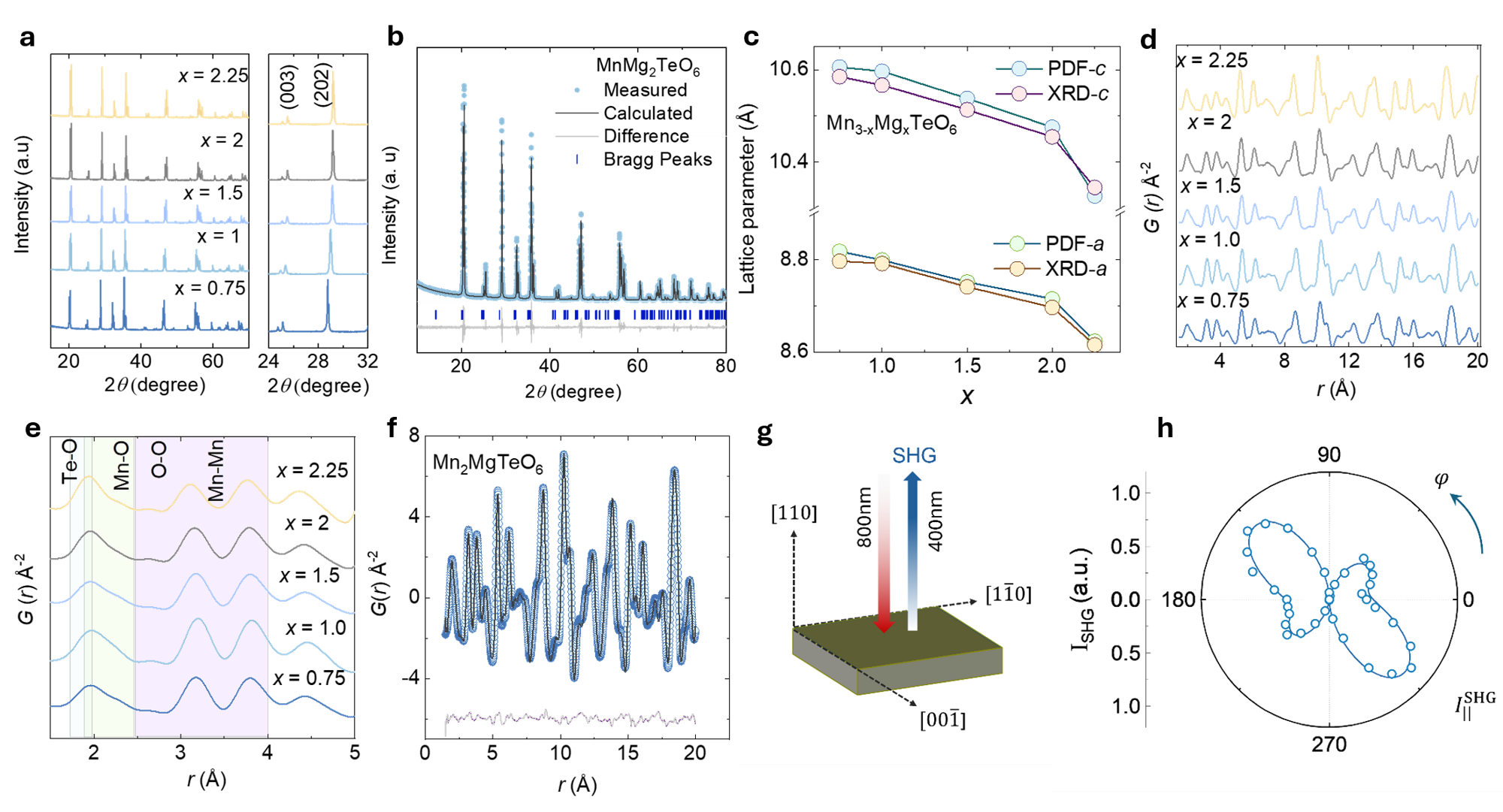}
  \captionsetup{skip=4pt}
  \caption{(a) PXRD patterns across the Mg-substituted series, with an expanded view of the (003) and (202) reflections.
(b) Rietveld refinement for MnMg\textsubscript{2}TeO\textsubscript{6} (\(x=2.0\)).
(c) Lattice parameters \(a\) and \(c\) from PXRD and PDF data, both collected at 100~K.
(d,e) Experimental PDFs across the series and an expanded view of the short-range atomic correlations.
(f) PDF refinement for Mn\textsubscript{2}MgTeO\textsubscript{6} (\(x=1.0\)).
(g) Experimental geometry for rotational-anisotropy SHG measurements on the (110) surface of MnMg\textsubscript{2}TeO\textsubscript{6}.
(h) SHG intensity measured at 230~K (open circles) and the fit assuming \(C_3\) symmetry (solid line).}
  \label{fig:2}
\end{figure}

We examined the average crystal structure by X-ray diffraction and the local structure by X-ray synchrotron pair distribution function (PDF) analysis.
Across the series (\(0.75 \leq x \leq 2.25\)), the powder X-ray diffraction (PXRD) patterns refine in \(R\bar{3}\), and the (202) reflection shifts to higher \(2\theta\) with increasing Mg content (Figure~\ref{fig:2}a,b).
Both PXRD and PDF refinements show that \(a\) and \(c\) decrease monotonically, with a steeper drop between \(x=2.0\) and 2.25 (Figure~\ref{fig:2}c). 
Single-crystal diffraction on MnMg\textsubscript{2}TeO\textsubscript{6} favors \(R\bar{3}\) at both 302 and 100~K, giving no indication of a symmetry-breaking transition on cooling to 100~K.
At 100~K, the weighted residual on squared structure factors, \(wR_2\), is 0.0417 for \(R\bar{3}\) and 0.1014 for \(R3\), even though the refinement of the centrosymmetric structure uses only 33 parameters compared with 73 for \(R3\) (Table~S5). This confirms that the average, centrosymmetric trigonal structure (\(R\bar{3}\)) of Mn\textsubscript{3\textminus{}\textit{x}}Mg\textsubscript{\textit{x}}TeO\textsubscript{6} remains unchanged. Similar preservation of the average structure has also been observed in Mn\textsubscript{1.5}Cd\textsubscript{1.5}TeO\textsubscript{6},\cite{Ivanov2012} while Zn- or Co-substitution has been demonstrated to change the extended structure of the parent compound.\cite{Li2020,Hung2014,SolanaMadruga2021}

Within the average, centrosymmetric trigonal structure, the PDFs reveal changes in the local oxygen coordination.
The peak near 2~\AA{} contains overlapping Te--O and \textit{A}--O (\textit{A} = Mn, Mg) contributions, and its profile changes with Mg content, while the principal features at larger \(r\) remain recognizable across the series (Figure~\ref{fig:2}d,e).
To test whether the local coordination breaks inversion symmetry, we compared PDF refinements in \(R\bar{3}\) and its noncentrosymmetric space group \(R3\), which allows atoms related by an inversion center in the average structure to displace independently.
The distinction is most pronounced for Mn\textsubscript{2}MgTeO\textsubscript{6} (\(x=1.0\)), where allowing these displacements reduces the weighted PDF fit residual, \(R_w\), from 19.55\% to 12.44\%, supporting a local noncentrosymmetric structure (Figure~\ref{fig:2}f, Figures~S2 and S3, and Table~S4).
The preference for \(R3\) is ambiguous at other doping concentrations, as the refinement models give nearly identical \(R_w\) values at \(x=0.75\), 1.5, 2.0, and 2.25 (Figure~S1, S2, S3 and Table~S4). 
At \(x=2.25\), both models give an isotropic atomic displacement parameter of \(U_{\mathrm{iso}}(\mathrm{Mn})\approx0.080\)~\AA{}\textsuperscript{2}, nearly eight times the value at \(x=2.0\), while \(U_{\mathrm{iso}}(\mathrm{Te})\) remains near 0.006~\AA{}\textsuperscript{2} (Table~S4).
This increase is consistent with greater positional disorder at the remaining Mn sites.

We used second-harmonic generation (SHG) to independently probe inversion symmetry breaking.\cite{Ivanov2011,Ivanov2017,Carolus2011}
The bulk electric-dipole (ED) contribution to SHG is forbidden in centrosymmetric \(R\bar{3}\) but allowed in noncentrosymmetric \(R3\).\cite{Boyd2020}
Rotational-anisotropy SHG (RA-SHG) measurements were performed on the (110) surface of a MnMg\textsubscript{2}TeO\textsubscript{6} crystal at 230~K in a parallel-polarization configuration (Figure~\ref{fig:2}g).

The incident 800~nm beam with an average power of 2.2~mW and a spot diameter of approximately \(40\,\mu\mathrm{m}\) gives an average intensity of \(175\,\mathrm{W\,cm^{-2}}\).
The reflected SHG signal was collected over 30~s, yielding \(1.18\times10^7\) counts on an Andor electron-multiplying charge-coupled device (EMCCD).
With an electron-multiplication gain of 300 and a quantum efficiency of 0.55 at 400~nm, the estimated SHG power is \(8.62\,\mathrm{fW}\).
From the intensity dependence \(I_{2\omega}\propto|\chi_{\mathrm{eff}}^{ (2)}|^2I_\omega^2\), we estimated an effective nonlinear coefficient \(d_{\mathrm{eff}}\approx3.75\,\mathrm{pm\,V^{-1}}\).

To examine whether the angular dependence of the SHG response is consistent with the local symmetry suggested by PDF analysis, we fitted the RA-SHG pattern using the ED susceptibility tensor of the noncentrosymmetric point group \(C_3\),\cite{Boyd2020}
\begin{equation}
\chi_{ijk}^{\mathrm{ED}}(C_3)=
\begin{pmatrix}
\begin{pmatrix}\chi_{xxx}\\-\chi_{yyy}\\\chi_{xxz}\end{pmatrix} &
\begin{pmatrix}-\chi_{yyy}\\-\chi_{xxx}\\\chi_{xyz}\end{pmatrix} &
\begin{pmatrix}\chi_{xzx}\\\chi_{xzy}\\0\end{pmatrix}\\[4pt]
\begin{pmatrix}-\chi_{yyy}\\-\chi_{xxx}\\-\chi_{xyz}\end{pmatrix} &
\begin{pmatrix}-\chi_{xxx}\\\chi_{yyy}\\\chi_{xxz}\end{pmatrix} &
\begin{pmatrix}-\chi_{xzy}\\\chi_{xzx}\\0\end{pmatrix}\\[4pt]
\begin{pmatrix}\chi_{zxx}\\\chi_{zxy}\\0\end{pmatrix} &
\begin{pmatrix}-\chi_{zxy}\\\chi_{zxx}\\0\end{pmatrix} &
\begin{pmatrix}0\\0\\\chi_{zzz}\end{pmatrix}
\end{pmatrix}.
\label{eq:tensor}
\end{equation}
The susceptibility tensor was transformed from the crystallographic to the laboratory coordinate system according to
\begin{equation}
\chi_{i'j'k'}=R_{i'i}R_{j'j}R_{k'k}\chi_{ijk},
\label{eq:transform}
\end{equation}
where \(R\) is the rotation matrix and the laboratory axes are defined as
\[
z'\parallel[110],\qquad x'\parallel[00\bar{1}],\qquad y'\parallel[1\bar{1}0].
\]
The induced nonlinear polarization is given by
\begin{equation}
P_{i'}(2\omega)=\varepsilon_0\sum_{j'k'}\chi_{i'j'k'}E_{j'}(\omega)E_{k'}(\omega).
\label{eq:polarization}
\end{equation}
For parallel incident and detected polarizations, the angular dependence of the SHG intensity takes the form
\begin{equation}
I_{\parallel}^{2\omega}(\varphi)=
\left|A\cos\varphi+B\sin\varphi+C\cos(3\varphi)+D\sin(3\varphi)\right|^2,
\label{eq:ra}
\end{equation}
where \(A\), \(B\), \(C\), and \(D\) are linear combinations of the symmetry-allowed susceptibility tensor elements.

The \(C_3\) model reproduces the measured angular dependence of the SHG intensity (Figure~\ref{fig:2}h).
Because \(R3\) and \(P3\) share the same point group, RA-SHG cannot distinguish between these two space groups.
The lower-symmetry \(P1\) model also accommodates the experimental pattern through additional independent tensor elements.
Although a surface contribution cannot be excluded in the reflection geometry, the SHG response is consistent with the local inversion-symmetry breaking suggested by PDF refinements within the centrosymmetric average structure.

\begin{figure}[!t]
  \centering
  \includegraphics[width=0.9\linewidth,height=0.6\textheight,keepaspectratio]{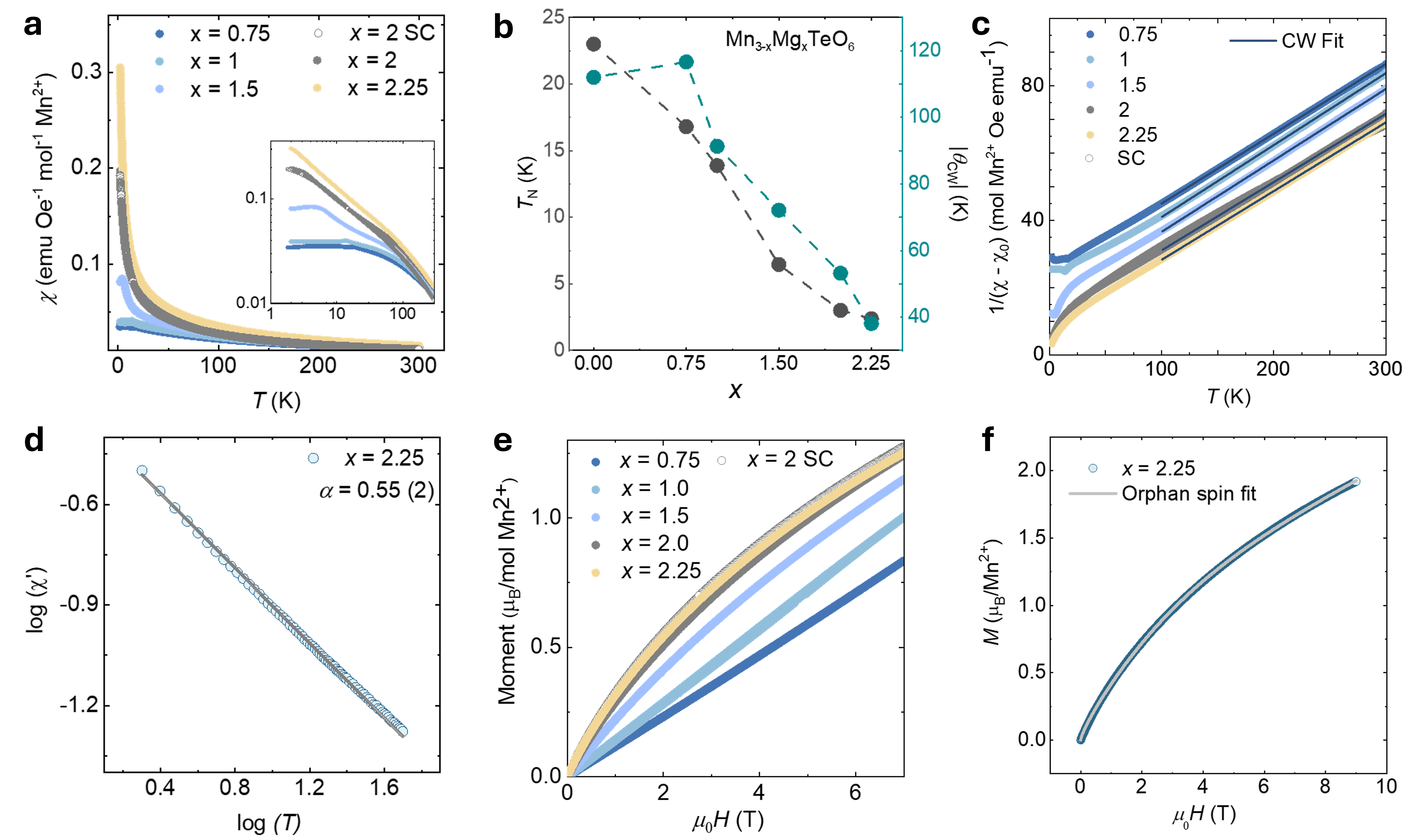}
  \captionsetup{skip=4pt}
  \caption{(a) DC susceptibility at 0.1~T, with the same data on logarithmic axes in the inset.
  SC denotes the \(x=2.0\) single crystal in panels (a), (c), and (e).
  (b) Characteristic temperatures from susceptibility and \(|\theta_{\mathrm{CW}}|\) as a function of Mg content.
  (c) Inverse susceptibility corrected for \(\chi_0\), with Curie--Weiss fits from 100 to 300~K.
  (d) Power-law fit to the real component of the alternating-current (AC) susceptibility for \(x=2.25\).
  (e) Isothermal magnetization at 2~K.
  (f) Two-component fit to the 2~K magnetization for \(x=2.25\).}
  \label{fig:3}
\end{figure}

To connect the local structural and electronic changes induced by Mg substitution to magnetic properties, we performed magnetization measurements.
The parent compound orders at 23~K.\cite{Ivanov2011, Elliston1974} Direct-current (DC) magnetic susceptibility, \(\chi_{\mathrm{dc}}\), measured at 0.1~T shows that the N\'eel temperature, \(T_N\), decreases to 16.8, 13.8, 7, and 3~K for \(x=0.75\), 1.0, 1.5, 2.0, and 2.25 respectively (Figure~\ref{fig:3}a-b).
For \(x=2.0\), the single-crystal and polycrystalline samples show similar magnetic properties.

The high-temperature susceptibility shows that appreciable antiferromagnetic (AFM) interactions persist in the Mg-doped series.
Between 100 and 300~K, the data follow the Curie--Weiss expression \(\chi_{\mathrm{dc}}(T)=\chi_0+C/(T-\theta_{\mathrm{CW}})\), where \(C\) is the Curie constant, \(\theta_{\mathrm{CW}}\) is the Curie--Weiss temperature, and \(\chi_0\) is the temperature-independent susceptibility (Figure~\ref{fig:3}c).
The fitted effective moments are slightly larger than the spin-only value of \(5.92\,\mu_{\mathrm B}\) for high-spin Mn\textsuperscript{2+}.
For \(x=0.75\) and 1.0, the frustration parameter \(f=|\theta_{\mathrm{CW}}|/T_N\)\cite{Ivanov2011} is approximately 7, compared with 4.8 for the parent compound, indicating that chemical substitution promotes frustration (Figure~\ref{fig:3}b).
At \(x=2.25\), \(\theta_{\mathrm{CW}}\) remains appreciably negative at \(-38\)~K, compared with \(-116\)~K at \(x=0.75\). Overall, the magnitude of \(\theta_{\mathrm{CW}}\) goes down as the Mg substitution concentration increases, indicating a decrease in AFM magnetic interactions. 

The low-temperature susceptibility also reveals a contribution from moments that respond readily to an applied field.
For \(x=0.75\) and 1.0, the zero-field-cooled and field-cooled susceptibilities separate below \(T_N\), and the upturn at \(x=0.75\) suggests that some Mn moments remain weakly coupled even within the ordered state (Figure~S4).
To test for the frequency-dependent susceptibility maximum characteristic of spin-glass freezing,\cite{Mydosh1996,Kundu2020, Heringer2020} we measured the real component of the alternating-current susceptibility, \(\chi'\), from 10 to 670~Hz.
The maxima for \(x=0.75\), 1.0, and 1.5 show no resolvable frequency shift, while \(\chi'\) for \(x=2.25\) increases continuously on cooling (Figure~S5).
These measurements give no evidence for conventional spin-glass freezing over the frequency range examined.
At \(x=2.25\), the DC susceptibility follows an approximate power law from 2 to 100~K, and a separate fit to the AC susceptibility gives \(\chi'\propto T^{-\alpha_\chi}\) with \(\alpha_\chi=0.55(2)\) (Figure~\ref{fig:3}a,d). This behavior suggests unconventional magnetic correlations or a broad distribution of magnetic interaction energy scales. 

The field dependence of magnetization provides a means to assess how much of the Mg-rich response is attributable to weakly coupled moments.
At 2~K, \(M(H)\) is nearly linear for \(x=0.75\) and 1.0, develops low-field curvature at \(x=1.5\), and becomes distinctly sublinear for \(x=2.0\) and 2.25 (Figure~\ref{fig:3}e).
For \(x=2.25\), we fitted the positive-field magnetization to a saturating contribution from weakly coupled moments (orphan spins) and a power-law term, \(A(\mu_0H)^{\alpha_M}\), where \(A\) is the amplitude and \(\alpha_M\) is the field exponent (Eq.~(S2)).\cite{Kimchi2018,Kancko2026}
The fit gives an orphan-spin weight of \(n_{\mathrm{orp}}=0.4483(13)\) per Mn, an interaction temperature of \(T^*=-0.375(8)\)~K, and \(\alpha_M=0.7362(6)\) (Figure~\ref{fig:3}f).
At 9~T, the orphan-spin contribution is nearly saturated and accounts for only \(0.44\,\mu_{\mathrm B}\) per Mn of the measured \(1.9\,\mu_{\mathrm B}\) per Mn.
Thus, weakly coupled moments contribute to the low-field curvature, while most of the magnetization at 9~T comes from a component that continues to polarize with field.
Together with the negative \(\theta_{\mathrm{CW}}\) and the absence of an ordering down to 2~K, this response supports a crossover to predominantly short-range AFM correlations in the most Mg-rich composition.

\begin{figure}[!t]
  \centering
  \includegraphics[width=0.9\linewidth,height=0.67\textheight,keepaspectratio]{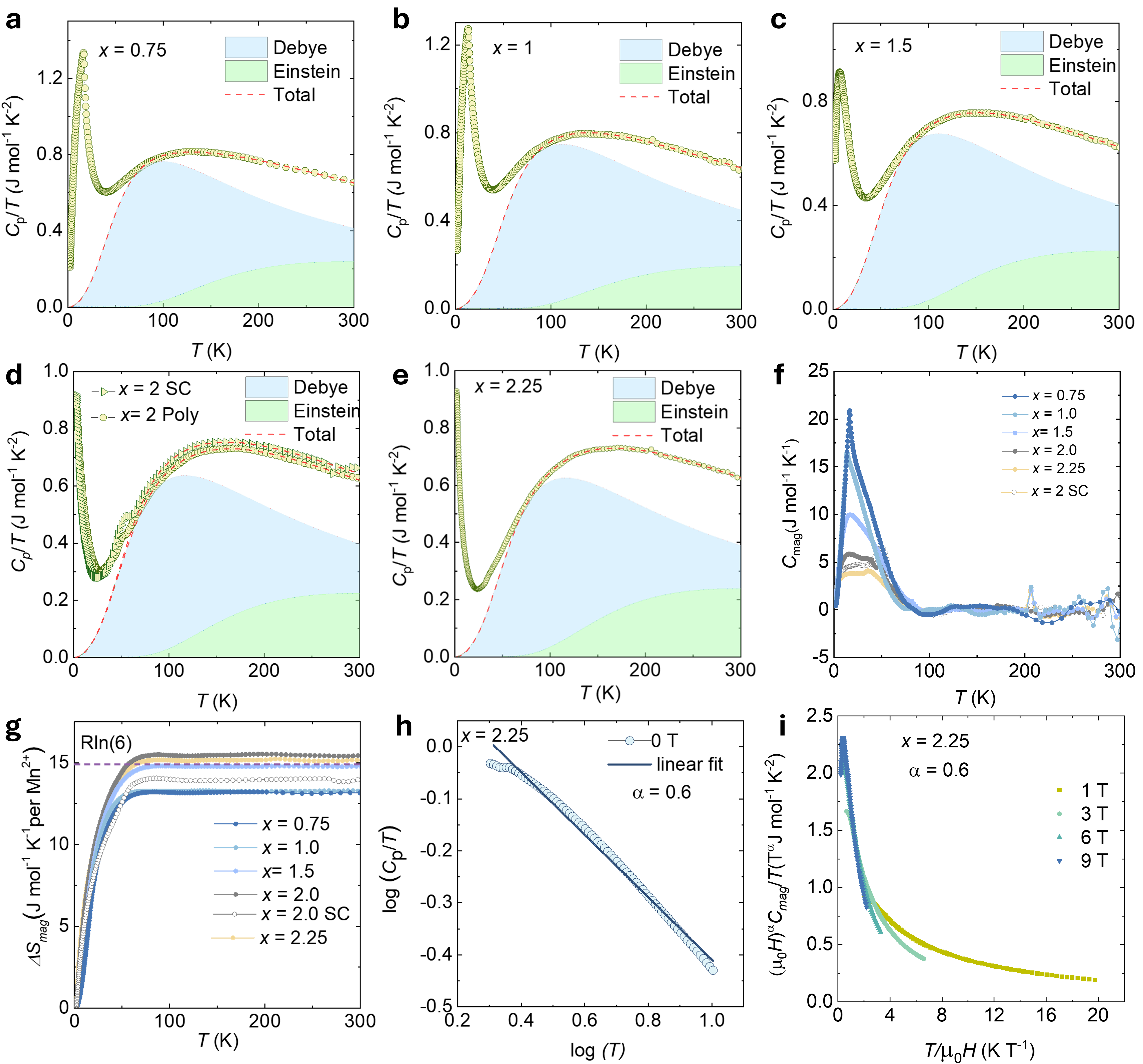}
  \captionsetup{skip=4pt}
  \caption{(a--e) Zero-field \(C_p/T\) across the Mg-substituted series.
  Panel (d) compares single-crystal (triangles) and polycrystalline (circles) samples of \(\mathrm{MnMg_2TeO_6}\) (\(x=2.0\)).
  Shading indicates the Debye and Einstein contributions, and the dashed line shows their sum.
  (f) Magnetic heat capacity and (g) magnetic entropy per mole of Mn.
  (h) Zero-field power-law fit to \(C_p/T\) for \(x=2.25\).
  (i) Field scaling of \(C_{\mathrm{mag}}/T\) for \(x=2.25\) at 1, 3, 6, and 9~T.}
  \label{fig:4}
\end{figure}

Heat capacity provides a thermodynamic probe for assessing whether the magnetic susceptibility reflects a bulk transition in Mn\textsubscript{3\textminus{}\textit{x}}Mg\textsubscript{\textit{x}}TeO\textsubscript{6}.
For \(x=0.75\) and 1.0, the sharp \(\lambda\)-type anomalies in \(C_p/T\) coincide with the susceptibility maxima at 16.8 and 13.8~K, respectively, confirming bulk AFM transitions (Figure~\ref{fig:4}a,b).
The transition temperatures change slightly with fields up to 9~T (Figure~S6).
At \(x=1.5\), the anomaly shifts to lower temperature and broadens, consistent with the broad maximum in susceptibility (Figure~\ref{fig:4}c).
For \(x=2.0\) and 2.25, no sharp transition is resolved down to 2~K, although the low-temperature \(C_p/T\) remains sensitive to magnetic field and is suppressed with increasing field (Figure~\ref{fig:4}d,e and Figure~S6).
The single-crystal and polycrystalline samples of MnMg\textsubscript{2}TeO\textsubscript{6} show a similar behavior, confirming the consistency in the \(x=2.0\) doping concentration (Figure~\ref{fig:4}d).

\begin{table}[htbp]
\centering\small
\caption{Debye and Einstein temperatures (\(\Theta_D\) and \(\Theta_E\)), corresponding oscillator strengths (\(n_D\) and \(n_E\)), and recovered magnetic entropy per mole of Mn (\(\Delta S_{\mathrm{mag}}\)) for polycrystalline \(\mathrm{Mn}_{3-x}\mathrm{Mg}_x\mathrm{TeO}_6\).}
\label{tab:1}
\setlength{\tabcolsep}{4pt}
\begin{tabular}{@{}ccccccc@{}}
\toprule
\(x\) & \(\Theta_D\) (K) & \(\Theta_E\) (K) & \(n_D\) & \(n_E\) & \(n_D+n_E\) & \(\Delta S_{\mathrm{mag}}\) (J~mol\(_{\mathrm{Mn}}^{-1}\)~K\(^{-1}\)) \\
\midrule
0.75 & 354(4)  & 767(12) & 5.3(1) & 4.8(1) & 10.1 & 13.2 \\
1.0  & 327(13) & 664(17) & 4.5(2) & 5.1(2) &  9.6 & 13.3 \\
1.5  & 367(6)  & 707(10) & 4.7(1) & 4.9(1) &  9.6 & 14.8 \\
2.0  & 419(6)  & 776(13) & 5.3(1) & 4.5(1) &  9.8 & 15.5 \\
2.25 & 410(6)  & 753(12) & 5.0(1) & 4.9(1) &  9.9 & 15.2 \\
\bottomrule
\end{tabular}
\end{table}

To isolate the magnetic heat capacity, \(C_{\mathrm{mag}}\), we fitted the measured constant-pressure heat capacity, \(C_p\), between 75 and 300~K with one Debye and one Einstein term and extrapolated their sum to obtain the lattice contribution, \(C_{\mathrm{lattice}}\), giving \(C_{\mathrm{mag}}=C_p-C_{\mathrm{lattice}}\).The heat capacity of nonmagnetic Mg\textsubscript{3}TeO\textsubscript{6} and a comparison of alternative lattice heat-capacity models for Mn\textsubscript{2}MgTeO\textsubscript{6} are provided in Figures~S7 and S8, respectively.
The fitted oscillator strengths sum to 9.6--10.1, close to the ten atoms per formula unit (Table~\ref{tab:1}).
Figure~\ref{fig:4}f shows that Mg substitution changes both the magnitude and the shape of \(C_{\mathrm{mag}}\).
The sharp peak at \(x=0.75\) reaches approximately 21~J~mol\(^{-1}\)~K\(^{-1}\), while the broader maximum at \(x=1.5\) reaches only about 10~J~mol\(^{-1}\)~K\(^{-1}\).
At \(x=2.25\), a broad magnetic contribution approaches approximately 4~J~mol\(^{-1}\)~K\(^{-1}\).
The decrease in peak height partly reflects the smaller number of Mn moments per formula unit, while the broadening shows that magnetic entropy is released over a range of temperatures as long-range order is suppressed.

Normalizing the entropy per mole of Mn reveals how the \(S = 5/2\) spin moment changes upon Mg doping.
Integration of \(C_{\mathrm{mag}}/T\) gives 13.2--15.5~J~mol\(_{\mathrm{Mn}}^{-1}\)~K\(^{-1}\) across the series, with most of the entropy recovered by 100~K (Figure~\ref{fig:4}g).
At \(x=2.25\), the estimated entropy is 15.2~J~mol\(_{\mathrm{Mn}}^{-1}\)~K\(^{-1}\), close to \(R\ln 6=14.9\)~J~mol\(_{\mathrm{Mn}}^{-1}\)~K\(^{-1}\) for high-spin Mn\textsuperscript{2+} (\(S=5/2\)).
Thus, even after the long-range order disappears, the broad magnetic anomaly in heat capacity accounts for nearly the full spin entropy of the remaining Mn ions.

To test whether the short-range correlations inferred for \(x=2.25\) also contribute to its low-temperature thermodynamics, we examined whether the power-law upturn in susceptibility has a counterpart in the heat capacity.
Between 2 and 10~K, the zero-field data follow \(C_p/T\propto T^{-\alpha}\) with \(\alpha\approx0.6\), close to the exponent \(\alpha_\chi=0.55(2)\) obtained from AC susceptibility (Figure~\ref{fig:4}h).
Using \(\alpha=0.6\), the finite-field curves of \((\mu_0H)^\alpha C_{\mathrm{mag}}/T\)\cite{Kimchi2018,Kancko2026} overlap over a limited range of \(T/(\mu_0H)\) and separate at larger values (Figure~\ref{fig:4}i).
The similar zero-field power laws and the broad magnetic heat-capacity maximum support short-range correlations for \(x=2.25\), while the limited-field scaling leaves the microscopic origin of the power laws behavior to be further investigated.

\begin{figure}[!t]
  \centering
  \includegraphics[width=0.9\linewidth,height=0.67\textheight,keepaspectratio]{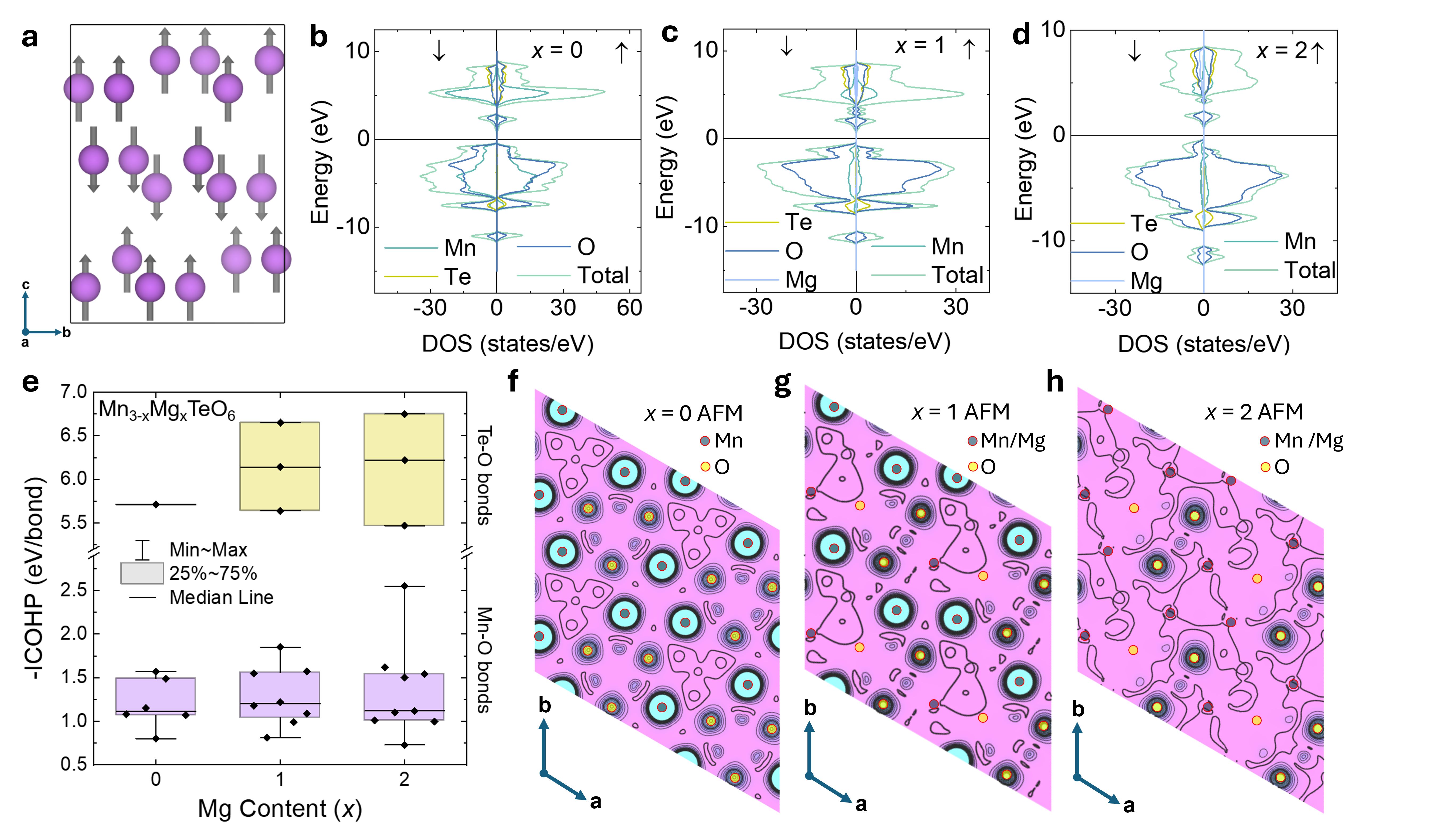}
  \captionsetup{skip=4pt}
  \caption{(a) Collinear AFM model of \(\mathrm{Mn_3TeO_6}\) with Mn moments aligned along the \(c\) axis.
    (b--d) Spin-resolved total and element-projected densities of states (DOS) for Mn\textsubscript{3\textminus{}\textit{x}}Mg\textsubscript{\textit{x}}TeO\textsubscript{6}, \(x=0\), 1, and 2, respectively.
  (e) Distributions of \(-\mathrm{ICOHP}\) for Te--O and Mn--O bonds at each composition.
  Diamonds denote individual calculated bond values.
  (f--h) Spin-density maps viewed along the \(c\) axis for \(x=0\), 1, and 2, respectively.}
  \label{fig:5}
\end{figure}

We performed density functional theory calculations with an on-site Hubbard correction (DFT+\(U\)) and analyzed the bonding using the Local Orbital Basis Suite Towards Electronic-Structure Reconstruction (LOBSTER) code\cite{Maintz2016} for \(x=0\), 1, and 2.
Figure~\ref{fig:5}a shows the collinear AFM model used for Mn\textsubscript{3}TeO\textsubscript{6}, with Mn moments aligned parallel or antiparallel to the \(c\) axis. For comparison, the ferromagnetic spin configuration and corresponding electronic density of states of Mn\textsubscript{3}TeO\textsubscript{6} are shown in Figure~S10.
All three AFM models exhibit a gap in both spin channels, and the overlap of Mn and O states in the upper valence band is consistent with Mn--O hybridization throughout the series (Figure~\ref{fig:5}b--d).
For each Mn--O and Te--O band, we evaluated the integrated crystal orbital Hamilton population (ICOHP)\cite{Dronskowski1993} and report its negative, \(-\mathrm{ICOHP}\), so that larger positive values indicate a greater net bonding contribution from occupied states (Figure~\ref{fig:5}e).

The Te--O bonds retain large \(-\mathrm{ICOHP}\) values of 5.47--6.75~eV per bond across the three compositions, consistent with strong bonding within the TeO\textsubscript{6} octahedra.
The Mn--O bonds show a different response to substitution.
Their median \(-\mathrm{ICOHP}\) remains between 1.12 and 1.20~eV per bond, yet the largest value increases from 1.57 to 1.85 to 2.55~eV per bond for \(x=0\), 1, and 2, respectively.
At \(x=2\), the value of 2.55~eV per bond belongs to the shortest Mn--O distance (1.83~\AA{}), while the other Mn--O bonds span 0.73--1.62~eV per bond, close to the full range of 0.80--1.57~eV per bond in the parent compound.
The broad distribution at \(x=2\) therefore arises primarily from the strengthening of one short Mn--O bond, even though most of the remaining Mn--O bonds retain bonding contributions comparable to those of the parent compound.

This modification in Mn--O bonds has a magnetic consequence. The strength of oxygen-mediated exchange depends in part on Mn--O hybridization,\cite{Anderson1959} so differences among the remaining Mn--O bonds can introduce differences in Mn--O--Mn exchange pathways.
At the same time, replacing Mn with Mg decreases the length scales of the magnetic network, as illustrated by the increasing separation between Mn-centered regions in the spin-density maps (Figure~\ref{fig:5}f--h).
Together, the modification of Mn--O bonds and spin-density maps provides a chemical basis for the crossover seen in susceptibility and heat capacity.

In summary, isovalent Mg substitution in \(\mathrm{Mn}_{3-x}\mathrm{Mg}_x\mathrm{TeO}_6\) (\(0.75\leq x\leq2.25\)) contracts the lattice while preserving the average \(R\bar{3}\) structure.
PDF refinements and RA-SHG measurements substantiate local inversion symmetry breaking within the globally centrosymmetric trigonal structure. Magnetization measurements reveal a progressive reduction in both the Néel temperature and the magnitude of the Curie--Weiss temperature with increasing doping concentration. The AC susceptibility shows no evidence of conventional spin-glass freezing over the measured frequency range. Heat capacity measurements show the initially sharp anomaly associated with long-range magnetic ordering progressively broadens. This broadening, together with the power-law scaling observed for \(x=2.25\), suggests the emergence of short-range magnetic correlations. Complementary chemical bonding analysis and spin density calculations provide microscopic insights into how magnetic exchange pathways are modified upon substitution. Collectively, these results highlight isovalent substitution of magnetic ions with nonmagnetic counterparts as a versatile chemical strategy for tailoring local structural distortions and exchange pathways, reshaping the microscopic exchange landscape and promoting the evolution from long-range magnetic order to short-range magnetic correlations. Beyond magnetic phase evolution, this work demonstrates the importance of local symmetry and electronic structure in governing collective behavior, offering a chemical perspective on the design and control of emergent states of matter. 

\section{Associated Content}
\textbf{Supporting Information.} Synthesis, experimental and computational methods, crystallographic parameters, selected bond lengths and angles, pair distribution function refinements, and rotational-anisotropy second-harmonic generation analysis.
Magnetic and thermal data include DC and AC susceptibility, the two-component magnetization fit for \(x=2.25\), field-dependent heat capacity, and a comparison of lattice heat-capacity models.
Additional figures show ultraviolet--visible absorption spectra with Mn\textsuperscript{2+} transition assignments and the calculated spin-resolved density of states for the ferromagnetic model of Mn\textsubscript{3}TeO\textsubscript{6}.

\section{Acknowledgments}
This work was supported by the Arnold and Mabel Beckman Foundation grant 2023 BYI and the Camille and Henry Dreyfus Foundation grant 2025 Camille Dreyfus Teacher-Scholar award TC-25-071. TTT acknowledges the U.S. National Science Foundation grant NSF-DMR-CAREER-2338014. W.J. acknowledges support by the Air Force Office of Scientific Research under Award No. FA9550-23-1-0499 and the NSF CAREER Award under Grant No. DMR-2339615. The X-ray total scattering measurements were performed on APS beam time award(s) (DOI: 10.46936/APS-188858/60013679) from the Advanced Photon Source, a U.S. Department of Energy (DOE) Office of Science user facility operated for the DOE Office of Science by Argonne National Laboratory under Contract No. DE-AC02-06CH11357. We also acknowledge Andrew Chuang for his assistance with the X-ray total scattering measurements.

\section{AI use disclosure}

K.R.K. used the AI assistant Claude (Anthropic) to assist with the text (wording, clarity, and grammar) and LaTeX formatting. K.R.K. reviewed, verified, and corrected the AI-assisted content and takes full responsibility for this.

\FloatBarrier
\bibliography{reference}
\end{document}